\documentclass[twoside,11pt,letter]{article}

\usepackage[margin=1in]{geometry}
\usepackage{amsmath, amssymb, amsthm}
\usepackage{bm}
\usepackage{hyperref}
\usepackage{enumitem}
\usepackage[dvipsnames]{xcolor}
\usepackage{setspace}

\hypersetup{
colorlinks=true,
linkcolor=MidnightBlue,
urlcolor=MidnightBlue,
citecolor=MidnightBlue
}

\renewcommand{\d}{\partial}

\newcommand{\R}{\mathbb{R}}
\newcommand{\bH}{\mathbb{H}}
\newcommand{\cB}{\mathcal{B}}
\newcommand{\cD}{\mathcal{D}}
\newcommand{\Tr}{\operatorname{Tr}}
\newcommand{\Ric}{\operatorname{Ric}}
\newcommand{\Scal}{\operatorname{Scal}}

\newcommand{\im}{\operatorname{Im}}

\theoremstyle{plain}
\newtheorem{theorem}{Theorem}[section]
\newtheorem{proposition}[theorem]{Proposition}
\newtheorem{lemma}[theorem]{Lemma}
\newtheorem{corollary}[theorem]{Corollary}

\theoremstyle{remark}
\newtheorem{remark}[theorem]{Remark}

\numberwithin{equation}{section}

\title{Constant curvature monotone metrics on quantum state spaces}

\author{Andrew Lesniewski\\
Department of Mathematics\\
Baruch College\\
One Bernard Baruch Way\\
New York, NY 10010\\
USA}

\date{}

\begin{document}

\maketitle

\begin{abstract}
We determine all monotone Riemannian metrics of constant sectional curvature on the state spaces of
finite quantum systems. For a qubit, constant scalar curvature, the Einstein condition, and constant
sectional curvature are equivalent. With the quantum Fisher normalization, a monotone metric of
constant sectional curvature $K$ exists on the qubit if and only if $0\le K\le1$, and it is then
unique. The resulting one-parameter family interpolates between a flat metric ($K=0$), the Wigner-Yanase metric ($K=\frac14$), and the Bures-Helstrom metric ($K=1$). The corresponding operator monotone functions
are
\begin{equation*}
f_c(t)=\frac{c^2(1-t)^2}{2(1+t)\,\sin^2\big(c\,(\frac{\pi}{2}-2\arctan\sqrt t)\big)}\,,
\end{equation*}
where $c=\sqrt K\in[0,1]$, and the values at $c=0$ and at $t=1$ are understood by continuity. In
particular the Bloch ball carries a flat monotone metric, under which it is isometric to a Euclidean
ball of radius $\pi/2$; the associated operator mean has the scalar form $P^2/A$, where $P$ is the
first Seiffert mean and $A$ the arithmetic mean. No monotone metric on the qubit has constant
negative curvature. In contrast, on the state space of an $n$-level system with $n\ge3$ the
Wigner-Yanase metric is the only monotone metric of constant sectional curvature, and in fact the
only one whose sectional curvature is bounded. Operator
monotonicity of $f_c$ is proved by a harmonic-function argument for $\arg f_c$ on a half-strip, and
the integral representation of $f_c$ is given explicitly. The rigidity for $n\ge3$ follows from a
totally geodesic submanifold which is a warped product with the qubit state space as its fiber.
\end{abstract}

\section{Introduction}
\label{sec:intro}

The monotone (or Petz) metrics on the state spaces of finite quantum systems are the families of
Riemannian metrics, one for each dimension $n$, that contract under every completely positive
trace-preserving map and reduce to the Fisher metric on commuting states. By Petz's theorem
\cite{P96} they are in one-to-one correspondence with the operator monotone functions
$f:(0,\infty)\to(0,\infty)$ satisfying $f(1)=1$ and $f(t)=tf(1/t)$; see also \cite{PS96,LR99}.
Throughout, a monotone metric on the state space of an $n$-level system means the member of such a
family in dimension $n$, on the manifold of faithful states; the qubit is the case $n=2$. The curvature of monotone metrics has been studied extensively
\cite{Di99,D99,GI03,A03,A06}. For the qubit two of them are known to have constant sectional
curvature:
\begin{itemize}
\item[(i)] The Bures-Helstrom metric, generated by
\begin{equation}
\label{eq:bh_f-def}
f_{BH}(t)=\frac{1+t}{2}\,,
\end{equation}
identifies the Bloch ball with a hemisphere of a round three-sphere \cite{Di99,D99}.
\item[(ii)] The Wigner-Yanase metric, generated by
\begin{equation}
\label{eq:wy_f-def}
f_{WY}(t)=\frac14(1+\sqrt t)^2\,,
\end{equation}
identifies the Bloch ball with a smaller spherical cap \cite{GI03}. In the normalization used here
it is the pull-back of the Hilbert-Schmidt metric under $\rho\mapsto2\sqrt\rho$, whose image lies in
a sphere of radius $2$. It is the only monotone metric that is the pull-back of the Hilbert-Schmidt
metric under a map $\rho\mapsto\varphi(\rho)$ defined by the functional calculus \cite{GI03}. The
same construction applies to an $n$-level system, so that the Wigner-Yanase metric has constant
sectional curvature $\frac14$ in every dimension \cite{GI03}.
\end{itemize}

Gibilisco and Isola remark in \cite[Section~6]{GI03} that it is not known whether there are other
monotone metrics of constant sectional and scalar curvature; see also \cite{Sl06}. This paper
settles the question for constant sectional curvature: \emph{which monotone metrics on the state
space of an $n$-level system have constant sectional curvature?} The answer depends on the
dimension. On the qubit it is a one-parameter family, and it does not depend on which of the three
usual notions of constant curvature is used. For $n\ge3$ it is the Wigner-Yanase metric alone.

\begin{theorem}
\label{thm:main}
Let $g$ be a monotone metric on the qubit state space, with the quantum Fisher normalization
\eqref{eq:metric}. The following are equivalent:
\begin{enumerate}[label=(\roman*)]
\item $g$ has constant scalar curvature;
\item $g$ is Einstein;
\item $g$ has constant sectional curvature;
\item the operator monotone function of $g$ is $f_c$ for some $c\in[0,1]$, where
\begin{equation}
\begin{split}
\label{eq:fc}
f_c(t)&=\frac{c^2(1-t)^2}{2(1+t)\,\sin^2\big(c\,(\frac{\pi}{2}-2\arctan\sqrt t)\big)}\,,\quad \text{ for }0<c\le1,\\
f_0(t)&=\frac{(1-t)^2}{2(1+t)\,\big(\frac{\pi}{2}-2\arctan\sqrt t\big)^2}\,,
\end{split}
\end{equation}
and $f_c(1)=1$.
\end{enumerate}
In this case the sectional curvature is $K=c^2$, $\Ric(g)=2c^2g$, and $\Scal(g)=6c^2$.
\end{theorem}

Here $f_1(t)=f_{BH}(t)$ and $f_{1/2}(t)=f_{WY}(t)$, so the family passes through the Bures-Helstrom
and Wigner-Yanase metrics. Its endpoint $c=0$ is a flat monotone metric,
\begin{equation*}
g_0=\frac{dr^2}{1-r^2}+(\arcsin r)^2\,d\Omega^2,
\end{equation*}
under which the Bloch ball is isometric to a Euclidean ball of radius $\pi/2$. There is no monotone
metric of constant negative curvature, and none of constant curvature larger than that of the
Bures-Helstrom metric. In the Bures normalization, which differs by a factor $\frac14$, the
admissible range reads $0\le K\le4$.

The continuum of Theorem~\ref{thm:main} is special to the qubit.

\begin{theorem}
\label{thm:hd-main}
Let $n\ge3$, and let $g$ be a monotone metric on the state space of an $n$-level system, with the
quantum Fisher normalization. The following are equivalent:
\begin{enumerate}[label=(\roman*)]
\item the sectional curvature of $g$ is bounded;
\item $g$ has constant sectional curvature;
\item $g$ is the Wigner-Yanase metric, that is, its operator monotone function is $f_{WY}$.
\end{enumerate}
In this case the sectional curvature is $K=\frac14$.
\end{theorem}

Thus, for $n\ge3$, the sectional curvature of every monotone metric other than the Wigner-Yanase
metric is unbounded. Together, Theorems~\ref{thm:main} and \ref{thm:hd-main} classify the monotone metrics of constant
sectional curvature in every dimension:
\begin{equation*}
\begin{array}{c|c|c}
n & \text{sectional curvature} & \text{monotone metric}\\ \hline
2 & 0\le K\le1 & f=f_c,\quad c=\sqrt K\\[1mm]
n\ge3 & K=\frac14 & f=f_{WY}
\end{array}
\end{equation*}

The geometric part of Theorem~\ref{thm:main} is elementary: for each $K$ there is exactly one
rotationally symmetric candidate. The content of the theorem is the operator monotonicity of $f_c$
for $0\le c\le1$ and its failure otherwise. The proof does not go through an integral
representation. Instead we pass to a variable in which the upper half-plane becomes a half-strip and
$f_c$ becomes a ratio of sines, and we show that a bounded harmonic branch of $\arg f_c$ has
boundary values in $[0,\pi]$ (Section~\ref{sec:proof}). The integral representation of $f_c$ is then
obtained explicitly (Section~\ref{sec:further}).

The proof of Theorem~\ref{thm:hd-main} is of a different nature and does not use operator
monotonicity (Section~\ref{sec:higher-dim}). For $n\ge3$ one can vary the weight of a qubit block of
the density matrix while retaining its internal state. This produces a totally geodesic submanifold
of the state space whose induced metric is a warped product with the qubit state space as its fiber, with a
warping function fixed by the classical Fisher metric. The curvature of the planes containing the
weight direction is $\frac14$ for every monotone metric. The curvature of a plane tangent to the
fiber is
\begin{equation*}
\frac14+\frac{K_2-\frac14}{p}\,,
\end{equation*}
where $p$ is the weight of the qubit block and $K_2$ is the sectional curvature of the qubit metric
on that plane. It remains bounded as $p\to0$ only if the qubit metric has constant curvature
$\frac14$. There is no such weight variable on the qubit itself.

The motivation for the question came from the Ricci
flow of monotone metrics \cite{L26}: the metrics of Theorem~\ref{thm:main} are exactly the monotone
qubit metrics $g$ for which the Ricci flow has a homothetic solution $g(t)=\sigma(t)\,g$.

\section{Monotone metrics on the qubit}
\label{sec:prelim}

\subsection{The metric}

Write a faithful qubit state as
\begin{equation*}
\rho=\frac12(I+\mathbf r\cdot\boldsymbol\sigma),\quad r=|\mathbf r|<1,
\end{equation*}
with eigenvalues
\begin{equation*}
\lambda_\pm=\frac{1\pm r}{2}\,,
\end{equation*}
and let $\cB$ denote the open Bloch ball $\{|\mathbf r|<1\}$. The monotone metric with function $f$
is rotationally symmetric and reads \cite{PS96}
\begin{equation}
\label{eq:metric}
g_f=\frac{dr^2}{1-r^2}+\frac{r^2}{(1+r)\,f\!\big(\frac{1-r}{1+r}\big)}\,d\Omega^2 ,
\end{equation}
where $d\Omega^2$ is the round metric on the unit two-sphere. The radial part is the same for all $f$.

In the geodesic radial coordinate $\tau=\arcsin r\in[0,\frac\pi2)$,
\begin{equation}
\begin{split}
\label{eq:warped}
g_f&=d\tau^2+\Phi(\tau)^2\,d\Omega^2,\\
\Phi(\tau)^2&=\frac{\sin^2\tau}{(1+\sin\tau)\,f\!\big(\frac{1-\sin\tau}{1+\sin\tau}\big)}\,.
\end{split}
\end{equation}
Conversely
\begin{equation}
\begin{split}
\label{eq:f-from-Phi}
f(t)&=\frac{r^2}{(1+r)\,\Phi(\arcsin r)^2}\,,\\
r&=\frac{1-t}{1+t}.
\end{split}
\end{equation}
An operator monotone function is real analytic, so $\Phi$ is real analytic on $[0,\frac\pi2)$ and
positive on $(0,\frac\pi2)$. Since $f(1)=1$, we have $\Phi(0)=0$ and $\Phi'(0)=1$. The symmetry
$f(t)=tf(1/t)$ is equivalent to the evenness of $\Phi(\arcsin r)^2$ in $r$, where the variable $r$
ranges over $(-1,1)$ for $t\in(0,\infty)$.

\subsection{Constant curvature}

For a metric of the form \eqref{eq:warped} the sectional curvature of a plane containing $\d_\tau$
is $-\Phi''/\Phi$, and that of the plane tangent to the spheres is $(1-\Phi'^2)/\Phi^2$ \cite{P16}.
Consequently
\begin{equation}
\label{eq:scal}
\Scal(g_f)=-4\,\frac{\Phi''}{\Phi}+2\,\frac{1-\Phi'^2}{\Phi^2}\,.
\end{equation}

\begin{lemma}
\label{lem:scalar}
Let $g=d\tau^2+\Phi(\tau)^2d\Omega^2$ on $[0,b)$, with $\Phi$ smooth, $\Phi(0)=0$, $\Phi'(0)=1$,
and $\Phi>0$ on $(0,b)$. If $\Scal(g)=6K$ is constant, then $\Phi''=-K\Phi$, and $g$ has constant
sectional curvature $K$.
\end{lemma}

\begin{proof}
By \eqref{eq:scal}, the condition $\Scal(g)=6K$ reads
\begin{equation*}
1-\Phi'^2-2\Phi\Phi''-3K\Phi^2=0.
\end{equation*}
Let
\begin{equation*}
M=\Phi\,\big(1-\Phi'^2-K\Phi^2\big).
\end{equation*}
Then
\begin{equation*}
M'=\Phi'\big(1-\Phi'^2-2\Phi\Phi''-3K\Phi^2\big)=0,
\end{equation*}
and $M(0)=0$, so $M$ vanishes identically. Since $\Phi>0$ away from the center,
$1-\Phi'^2=K\Phi^2$, and substituting this into the first equation gives $\Phi''=-K\Phi$. Both
sectional curvatures are then equal to $K$.
\end{proof}

The lemma shows that, in the presence of a regular center, constant scalar curvature produces no
additional candidates: regularity forces the integration constant $M$ to vanish. Since a
three-dimensional Einstein metric has constant sectional curvature, and constant sectional curvature
implies constant scalar curvature, conditions (i), (ii) and (iii) of Theorem~\ref{thm:main} are
equivalent for every metric of the form \eqref{eq:warped}, and each of them is equivalent to
$\Phi''=-K\Phi$ with $\Phi(0)=0$, $\Phi'(0)=1$. Hence
\begin{equation}
\label{eq:PhiK}
\Phi(\tau)=
\begin{cases}
\dfrac{\sin (c\tau)}{c}\,, &\text{ if } K=c^2>0,\\[2mm]
\tau, &\text{ if } K=0,\\[1mm]
\dfrac{\sinh(\kappa\tau)}{\kappa}\,, &\text{ if } K=-\kappa^2<0,
\end{cases}
\end{equation}
and each of these profiles does have constant curvature $K$. Thus for each $K$ there is at most one
candidate, and the question is for which $K$ the function \eqref{eq:f-from-Phi} is operator
monotone. Since
\begin{equation*}
\arcsin\frac{1-t}{1+t}=\frac\pi2-2\arctan\sqrt t,
\end{equation*}
for $t>0$, the profile $\Phi=c^{-1}\sin c\tau$ gives \eqref{eq:fc}. Equivalently, since
$1+r=\frac{2}{1+t}$,
\begin{equation}
\label{eq:fc-theta}
f_c(t)=\frac{1+t}{2}\,\Big(\frac{c\,\sin\theta}{\sin(c\theta)}\Big)^2,\qquad
\theta=\arcsin\frac{1-t}{1+t}\,,
\end{equation}
which makes the cases $c=1$ and, by the half-angle formula, $c=\frac12$ evident.

\subsection{Two standard facts}

Our proof uses two standard facts. First, L\"owner's theorem \cite{Lo34,Do74,Bh97} states that a function
$f:(0,\infty)\to\R$ is operator monotone if and only if it extends to an analytic function on the
upper half-plane $\bH_+$ with $\im f\ge0$. Second, every symmetric normalized operator monotone
function satisfies the inequality \cite{KA80,PS96}:
\begin{equation}
\label{eq:sandwich}
\frac{2t}{1+t}\le f(t)\le\frac{1+t}{2}\,.
\end{equation}

\begin{remark}
\label{rem:center}
For every monotone metric on the qubit the sectional curvature at the maximally mixed state is
\begin{equation*}
K_{\mathrm{center}}=1+6f''(1).
\end{equation*}
Indeed, $f'(1)=\frac12$ by symmetry, so $(1+r)f\big(\frac{1-r}{1+r}\big)=1+2f''(1)r^2+O(r^4)$ and
$\Phi(\tau)^2=\tau^2-\big(\frac13+2f''(1)\big)\tau^4+O(\tau^6)$. All three functions in
\eqref{eq:sandwich} have the same value and the same derivative at $t=1$, so
$-\frac12\le f''(1)\le0$ and
\begin{equation*}
-2\le K_{\mathrm{center}}\le1 .
\end{equation*}
\end{remark}

\section{Proof of Theorem~\ref{thm:main}}
\label{sec:proof}

By Section~\ref{sec:prelim} it remains to decide for which $K$ the function $f$ defined by
\eqref{eq:f-from-Phi} and \eqref{eq:PhiK} is operator monotone.

\subsection{The half-strip}

The M\"obius map
\begin{equation*}
t\mapsto r=\frac{1-t}{1+t}
\end{equation*}
sends $\bH_+$ onto the lower half-plane $\bH_-$, and $\sin$ is a conformal bijection of the half-strip
\begin{equation*}
S=\big\{\theta=x-iu:\ |x|<\frac\pi2,\ u>0\big\}
\end{equation*}
onto $\bH_-$, because $\sin(x-iu)=\sin x\cosh u-i\cos x\sinh u$. Hence
\begin{equation*}
t\mapsto\theta=\arcsin\frac{1-t}{1+t}
\end{equation*}
maps $\bH_+$ conformally onto $S$. It extends continuously to the boundary, with the following correspondences:
\begin{equation}
\label{eq:boundary}
\begin{split}
t\in(0,\infty)&\text{ corresponds to } \theta\in(-\frac\pi2,\frac\pi2),\\
t=-s,\ 0<s<1&\text{ corresponds to } \theta=\frac\pi2-iu,\quad \cosh u=\frac{1+s}{1-s}\,,\\
t=-s,\ s>1&\text{ corresponds to } \theta=-\frac\pi2-iu,\quad \cosh u=\frac{s+1}{s-1}\,.
\end{split}
\end{equation}
The points $t=1$ and $t=0$ correspond to $\theta=0$ and $\theta=\frac\pi2$, the point at infinity to
$\theta=-\frac\pi2$, and $t=-1$ to the end $u\to\infty$ of the strip.

By \eqref{eq:f-from-Phi}, the function $f$ becomes
\begin{equation}
\label{eq:F}
F(\theta)=\frac{\sin^2\theta}{(1+\sin\theta)\,\Phi(\theta)^2}
\end{equation}
in the variable $\theta$.

\subsection{The case $0\le K\le1$}

Let $0<c\le1$ and $\Phi(\theta)=c^{-1}\sin (c\theta)$. Then $F$ is analytic on a neighbourhood of
$S\cup(-\frac\pi2,\frac\pi2)$: the zeros of $\sin (c\theta)$ are the real points $k\pi/c$, of which
only $\theta=0$ lies in the closed strip, and there the singularity is removable. So $F$ is the
analytic continuation of $f_c$ to $\bH_+$, and it remains to show $\im F\ge0$ on $S$.

For $\theta=x-iu\in S$ the three numbers
\begin{equation*}
\begin{split}
&\sin\theta,\\ 
&1+\sin\theta,\\
&\sin (c\theta)=\sin(cx)\cosh(cu)-i\cos(cx)\sinh(cu)
\end{split}
\end{equation*}
have negative nonzero imaginary parts. For the last one this uses $|cx|<\frac\pi2$. Let $A,B,C\in(-\pi,0)$
denote their principal arguments. These are harmonic functions on $S$, and
\begin{equation}
\label{eq:h}
h=2A-B-2C
\end{equation}
is a harmonic function on $S$ with $F=|F|e^{ih}$ and $-2\pi<h<3\pi$. We do not assume that $h$ is
the principal argument of $F$; the argument below shows that it takes values in $[0,\pi]$.

We compute the boundary values of $h$, using \eqref{eq:boundary}.

\smallskip\noindent\emph{The real segment.} As $\theta\to x_0\in(0,\frac\pi2)$, all three numbers
tend to positive reals, so $h\to0$. As $\theta\to x_0\in(-\frac\pi2,0)$, we have $A\to-\pi$,
$B\to0$, $C\to-\pi$, so again $h\to0$.

\smallskip\noindent\emph{The right side.} As $\theta\to\frac\pi2-iu_0$ with $u_0>0$,
$\sin\theta\to\cosh u_0>1$, so $A\to0$ and $B\to0$, while
\begin{equation*}
\sin (c\theta)\to\sin\big(\frac{c\pi}{2}\big)\cosh(cu_0)-i\cos\big(\frac{c\pi}{2}\big)\sinh(cu_0)
\end{equation*}
lies in the closed fourth quadrant with positive real part. Hence
\begin{equation}
\label{eq:h-right}
h\to2\arctan\Big(\cot\big(\frac{c\pi}{2}\big)\,\tanh (cu_0)\Big)\in[0,(1-c)\pi].
\end{equation}

\smallskip\noindent\emph{The left side.} As $\theta\to-\frac\pi2-iu_0$, $\sin\theta\to-\cosh u_0$
and $1+\sin\theta\to1-\cosh u_0<0$, both from below, so $A\to-\pi$ and $B\to-\pi$; and
$\sin (c\theta)\to-\sin\big(\frac{c\pi}{2}\big)\cosh(cu_0)-i\cos\big(\frac{c\pi}{2}\big)\sinh(cu_0)$ lies in the closed
third quadrant, so $C\to-\pi+\arctan\big(\cot(\frac{c\pi}{2})\tanh(cu_0)\big)$. Hence
\begin{equation}
\label{eq:h-left}
h\to\pi-2\arctan\Big(\cot\big(\frac{c\pi}{2}\big)\,\tanh(cu_0)\Big)\in[c\pi,\pi].
\end{equation}

Transported to $\bH_+$, $h$ is a bounded harmonic function with continuous boundary values in
$[0,\pi]$ at every real point other than $t\in\{-1,0,1\}$. A bounded harmonic function on the
half-plane is the Poisson integral of its boundary values \cite[Ch.~I]{Ga07}, and a finite set has
harmonic measure zero, so $0\le h\le\pi$ on $\bH_+$; no separate condition at the end of the strip
is needed. Therefore $\im f_c=|f_c|\sin h\ge0$ on $\bH_+$, and $f_c$ is operator monotone by
L\"owner's theorem. Finally $f_0=\lim_{c\to0}f_c$ pointwise on $(0,\infty)$, and a pointwise limit
of operator monotone functions is operator monotone. The normalization $f_c(1)=1$ and the symmetry
$f_c(t)=tf_c(1/t)$ are immediate from \eqref{eq:F}, since $\Phi(\theta)^2$ is even and
$t=\frac{1-\sin\theta}{1+\sin\theta}$.

\subsection{The case $K>1$}

Let $c>1$. Then
\begin{equation*}
\begin{split}
\frac{\sin(c\tau)}{c}-\sin\tau&=-\frac{c^2-1}{6}\,\tau^3+O(\tau^5)\\
&<0
\end{split}
\end{equation*}
for small $\tau>0$, so by \eqref{eq:f-from-Phi}
\begin{equation*}
\begin{split}
f(t)&>\frac{1}{1+r}\\
&=\frac{1+t}{2}\,,
\end{split}
\end{equation*}
for $t\ne1$ near $1$, contradicting \eqref{eq:sandwich}. Equivalently, $K>1$ contradicts
Remark~\ref{rem:center}. The obstruction is local at the maximally mixed state and does not depend
on whether the profile stays positive. For instance $c=2$ gives $\Phi=\sin\tau\cos\tau$ and
$f(t)=\frac{(1+t)^3}{8t}$, which defines a smooth Riemannian metric of constant curvature $4$ on
$\cB$ that is not monotone.

\subsection{The case $K<0$}

Let $\Phi(\theta)=\kappa^{-1}\sinh(\kappa\theta)$ with $\kappa>0$. The function \eqref{eq:F} is
meromorphic on a neighbourhood of $S\cup(-\frac\pi2,\frac\pi2)$ and agrees with $f$ on the real
segment. It has a double pole at
\begin{equation*}
\theta_0=-\frac{i\pi}{\kappa}\in S,
\end{equation*}
where $\sinh\kappa\theta$ vanishes while $\sin\theta_0=-i\sinh\big(\frac\pi\kappa\big)\ne0$ and
$1+\sin\theta_0\ne0$. The corresponding point is $t_0=\frac{1+i\sigma}{1-i\sigma}\in\bH_+$ with
$\sigma=\sinh\big(\frac\pi\kappa\big)$. If $f$ were operator monotone, its analytic continuation to $\bH_+$
would be analytic across $(0,\infty)$ and agree with $F$ there, hence, by the identity theorem,
on $\bH_+$ away from the poles of $F$. It could then not be analytic at $t_0$. This completes the
proof of Theorem~\ref{thm:main}.

\begin{remark}
On the imaginary axis $\Phi(-iu)=-i\,X(u)$, where $X$ is the profile of the space form of curvature
$-K$. The pole at $\theta_0$ is the antipodal point of the sphere dual to the hyperbolic metric.
For $0<K\le1$ the dual is hyperbolic, and $X$ has no zero.
\end{remark}

\section{Further properties}
\label{sec:further}

\subsection{Boundary values and the integral representation}

For $0\le c\le1$ and $s>0$, $s\ne1$, let
\begin{equation*}
D_c(s)=\im f_c(-s+i0).
\end{equation*}

\begin{proposition}
\label{prop:density}
For $0<s<1$, let $u>0$ be defined by
\begin{equation}
\label{eq:u-def}
e^{u}=\frac{1+\sqrt s}{1-\sqrt s}\,.
\end{equation}
Then
\begin{equation}
\label{eq:density}
\begin{split}
D_c(s)&=\frac{c^2\cosh^2u}{1+\cosh u}\;
\frac{\sin(c\pi)\,\sinh(2cu)}{2\big(\sin^2(\frac{c\pi}{2})+\sinh^2(cu)\big)^2}\,,\quad\text{ for }0<c\le1,\\
D_0(s)&=\frac{\cosh^2u}{1+\cosh u}\;\frac{\pi u}{\big(\frac{\pi^2}{4}+u^2\big)^2}\,,
\end{split}
\end{equation}
and
\begin{equation}
\label{eq:density-sym}
D_c(s)=s\,D_c(s^{-1}),
\end{equation}
for $s>1$.
\end{proposition}

\begin{proof}
By \eqref{eq:boundary}, $\theta=\frac\pi2-iu$ with $\cosh u=\frac{1+s}{1-s}$, which is the stated
relation between $u$ and $s$. Write $\sin(c\theta)=a-ib$ with
\begin{equation*}
\begin{split}
a&=\sin\Big(\frac{c\pi}{2}\Big)\cosh(cu),\\
b&=\cos\Big(\frac{c\pi}{2}\Big)\sinh(cu).
\end{split}
\end{equation*}
Then
\begin{equation*}
\begin{split}
a^2+b^2&=\sin^2\Big(\frac{c\pi}{2}\Big)+\sinh^2(cu),\\
2ab&=\frac12\sin(c\pi)\sinh(2cu),\\
\im\,\frac{1}{(a-ib)^2}&=\frac{2ab}{(a^2+b^2)^2}\,.
\end{split}
\end{equation*}
Inserting this into \eqref{eq:F} yields the first formula in \eqref{eq:density}. The second is
obtained in the same way with $\Phi(\theta)=\theta$, or by letting $c\to0$. For
\eqref{eq:density-sym}, note that if $t\to-s$ from $\bH_+$ then $1/t\to-s^{-1}$ from $\bH_-$, so
$f_c(t)=tf_c(1/t)$ gives $f_c(-s+i0)=-s\,\overline{f_c(-s^{-1}+i0)}$.
\end{proof}

The function $D_1$ vanishes identically, in agreement with $f_1(t)=f_{BH}(t)$, and
$D_{1/2}(s)=\frac12\sqrt s$, in agreement with $f_{1/2}(t)=f_{WY}(t)$. For $0\le c<1$, $D_c$ is
strictly positive on $(0,1)\cup(1,\infty)$. For $s>1$ we let $u$ be defined by \eqref{eq:u-def}
with $s$ replaced by $s^{-1}$. Then, as $s\to1$ from either side, that is $u\to\infty$,
\begin{equation}
\begin{split}
\label{eq:density-asym}
D_c(s)&\sim2c^2\sin(c\pi)\,e^{(1-2c)u},\quad \text{ for } 0<c<1,\\
D_0(s)&\sim\frac{\pi e^{u}}{2u^3}\,,
\end{split}
\end{equation}
with $e^u\sim\frac{4}{|1-s|}$. Thus $D_c$ is unbounded near $s=1$ for $c<\frac12$ and tends to zero
there for $c>\frac12$, and it is locally integrable in all cases.

\begin{proposition}
\label{prop:representation}
For $0\le c\le1$,
\begin{equation}
\label{eq:representation}
f_c(t)=f_c(0)\,(1+t)+\frac1\pi\int_0^\infty\frac{t}{t+s}\,\frac{D_c(s)}{s}\,ds,
\end{equation}
where
\begin{equation}
\begin{split}
\label{eq:fc0}
f_c(0)&=\frac{c^2}{2\sin^2\big(\frac{c\pi}{2}\big)}\,,\quad\text{ for } 0<c\le1,\\
f_0(0)&=\frac{2}{\pi^2}\,.
\end{split}
\end{equation}
\end{proposition}

\begin{proof}
A positive operator monotone function on $(0,\infty)$ has a unique representation
\cite{Do74,Bh97}
\begin{equation*}
f(t)=\alpha+\beta t+\int_{(0,\infty)}\frac{t}{t+s}\,d\nu(s),
\end{equation*}
with $\alpha=f(0^+)$, $\beta=\lim_{t\to\infty}f(t)/t$, and $\nu$ a positive measure with
$\int(1+s)^{-1}d\nu(s)<\infty$. For $f=f_c$ the symmetry gives $\beta=f_c(0^+)$, and \eqref{eq:fc0}
follows from \eqref{eq:f-from-Phi} as $r\uparrow1$. By the Stieltjes inversion formula, the
absolutely continuous part of $\nu$ has density $D_c(s)/(\pi s)$. The function $F$ is analytic
across the vertical sides of $S$, so $f_c$ has analytic boundary values on $(-\infty,-1)$ and
$(-1,0)$, and $\nu$ has no singular part on $(0,1)\cup(1,\infty)$. It remains to exclude an atom at
$s=1$. An atom of mass $m$ would give $y\,\im f_c(-1+iy)\to m$ as $y\downarrow0$. For $t=-1+iy$
the strip coordinate satisfies $u=\log\frac1y+O(1)$, and \eqref{eq:F} gives
\begin{equation*}
\begin{split}
|f_c(-1+iy)|&=O\big(y^{2c-1}\big)\quad\text{ for } 0<c\le1,\\
|f_0(-1+iy)|&=O\Big(\frac{1}{y\log^2\frac1y}\Big),
\end{split}
\end{equation*}
so $m=0$.
\end{proof}

\subsection{Elementary properties of the family}

\begin{proposition}
\label{prop:elementary}
Let $0\le c\le1$ and let $g_c$ denote the monotone metric with function $f_c$.
\begin{enumerate}[label=(\roman*)]
\item $f_c(t)$ is strictly increasing in $c$ for each $t\ne1$. Hence $g_1\le g_c\le g_0$ as
quadratic forms, with equality in the radial direction.
\item $f_c(0)>0$, so $g_c$ extends continuously to tangential directions at the pure states.
\item $(\cB,g_c)$ is isometric to an open geodesic ball of radius $\frac\pi2$ in the simply
connected space form of curvature $c^2$. Its volume is
\begin{equation*}
\begin{split}
\mathrm{Vol}(g_c)&=\frac{\pi\,(c\pi-\sin (c\pi))}{c^3}\,,\quad \text{ for }0<c\le1,\\
\mathrm{Vol}(g_0)&=\frac{\pi^4}{6}.
\end{split}
\end{equation*}
\item In the metric completion, the sphere of pure states $\{\tau=\frac\pi2\}$ has second
fundamental form, with respect to the outward normal $\d_\tau$, equal to
$c\,\cot\big(\frac{c\pi}{2}\big)$ times its induced metric (and $\frac2\pi$ times it for $c=0$). It
is strictly convex for $c<1$ and totally geodesic only for $c=1$.
\item The family $g(t)=(1-4c^2t)\,g_c$, for $0\le t<\frac{1}{4c^2}$, is a homothetic solution of the
Ricci flow $\d_tg=-2\Ric(g)$; for $c=0$ it is stationary.
\end{enumerate}
\end{proposition}

\begin{proof}
(i) We have
\begin{equation*}
\begin{split}
\d_c\big(c^{-1}\sin(c\tau)\big)&=c^{-2}(c\tau\cos(c\tau)-\sin(c\tau))\\
&<0,
\end{split}
\end{equation*}
for $0<c\tau<\frac\pi2$, and $f$ is inversely proportional to $\Phi^2$ in \eqref{eq:f-from-Phi}.

\noindent
(ii) This is \eqref{eq:fc0}.

\noindent
(iii) The profile \eqref{eq:PhiK} is that of geodesic polar coordinates in the space form. The
volume is
$4\pi\int_0^{\pi/2}c^{-2}\sin^2(c\tau)\,d\tau$.

\noindent
(iv) The second fundamental form of
$\{\tau=\mathrm{const}\}$ in \eqref{eq:warped} is $(\Phi'/\Phi)$ times the induced metric.

\noindent
(v) By Theorem~\ref{thm:main}, $\Ric(g_c)=2c^2g_c$, and the Ricci tensor is invariant under constant
rescaling of the metric.
\end{proof}

By (iv), the reflection argument that extends the Bures-Helstrom metric to a closed round sphere
\cite{L26} is specific to $c=1$. The metrics $g(t)$ in (v) are monotone, but for $c>0$ and $t>0$
they no longer have the quantum Fisher normalization.

\begin{remark}[Geodesic distance]
\label{rem:distance}
Since a ball of radius $\frac\pi2$ in the space form of curvature $c^2\le1$ is geodesically convex,
the geodesic distance of $g_c$ is given by the law of cosines. For states with Bloch vectors
$r_j\mathbf n_j$, $|\mathbf n_j|=1$, and $\tau_j=\arcsin r_j$,
\begin{equation*}
d_c(\rho_1,\rho_2)=\frac1c\,\arccos\big(\cos(c\tau_1)\cos(c\tau_2)
+\sin(c\tau_1)\sin(c\tau_2)\,\mathbf n_1\cdot\mathbf n_2\big),
\end{equation*}
for $0<c\le1$, and
\begin{equation*}
d_0(\rho_1,\rho_2)=\big|\tau_1\mathbf n_1-\tau_2\mathbf n_2\big| .
\end{equation*}
In particular, in the coordinates $\mathbf x=(\arcsin r)\,\mathbf n$ the flat metric is the Euclidean
metric on the ball $|\mathbf x|<\frac\pi2$. By monotonicity, every qubit channel that maps faithful
states to faithful states is nonexpansive for each $d_c$. A general qubit channel $\mathcal E$ may
map faithful states to the boundary; since $d_c$ extends continuously to the closed Bloch ball,
which is the metric completion of $(\cB,d_c)$, and since the channels
$(1-\varepsilon)\mathcal E+\varepsilon\,\frac12I\,\Tr$, for $0<\varepsilon\le1$, preserve
faithfulness, $\mathcal E$ is a nonexpansive map of the completion. For $c=0$ it is a nonexpansive
map of a closed Euclidean ball.
\end{remark}

\subsection{The associated operator means}

By the Kubo-Ando theory \cite{KA80}, symmetric operator means correspond to the functions $f$ of
Petz's theorem. For positive definite matrices $X,Y$ the mean is
\begin{equation*}
X\,\sigma_f\,Y=X^{1/2}f\big(X^{-1/2}YX^{-1/2}\big)X^{1/2},
\end{equation*}
and for positive numbers $a,b$ it reduces to
\begin{equation*}
m_f(a,b)=a\,f\Big(\frac{b}{a}\Big).
\end{equation*}
Writing
\begin{equation*}
\begin{split}
A&=\frac{a+b}{2}\,,\\
\beta&=\arcsin\frac{a-b}{a+b}\,,
\end{split}
\end{equation*}
formula \eqref{eq:fc-theta} gives
\begin{equation}
\begin{split}
\label{eq:mean}
m_c(a,b)&=A\,\Big(\frac{c\,\sin\beta}{\sin c\beta}\Big)^{2},\quad \text{ for } 0<c\le1,\\
m_0(a,b)&=A\,\Big(\frac{\sin\beta}{\beta}\Big)^{2}\\
&=\frac{P(a,b)^2}{A(a,b)},
\end{split}
\end{equation}
where
\begin{equation*}
P(a,b)=\frac{a-b}{2\arcsin\frac{a-b}{a+b}}
\end{equation*}
is the first Seiffert mean \cite{Se87}. For $c=1$ and $c=\frac12$ one recovers the
arithmetic mean and $\big(\frac{\sqrt a+\sqrt b}{2}\big)^2$, respectively.

\begin{corollary}
\label{cor:seiffert}
The function $f_0$ is operator monotone. Equivalently, there is a symmetric operator mean $\sigma_0$
in the sense of Kubo and Ando whose restriction to positive numbers is $P^2/A$, and the monotone
metric it generates on the qubit is flat.
\end{corollary}

The corollary concerns the mean $\sigma_0$ defined by $f_0$ through the functional calculus. It
makes no assertion about the operator monotonicity of the function representing $P$ itself.

\begin{remark}
The functions $f_c$ generate monotone metrics on the state space of an $n$-level system for every
$n$. Theorem~\ref{thm:main} is a statement about $n=2$. By Theorem~\ref{thm:hd-main}, for $n\ge3$
these metrics have constant sectional curvature only if $c=\frac12$. For $c=1$ this is consistent
with the fact that the Bures-Helstrom metric is not Einstein when $n\ge3$ \cite{Di99}.
\end{remark}

\section{Higher-dimensional state spaces}
\label{sec:higher-dim}

In this section we prove Theorem~\ref{thm:hd-main}. The argument uses a totally geodesic submanifold
of the state space of an $n$-level system whose induced metric is a warped product with the qubit
state space as its fiber.

\subsection{The monotone metric on an $n$-level system}

Let $\cD_n$ denote the manifold of faithful states on $\mathbb C^n$. Its tangent space at $\rho$
consists of the traceless self-adjoint matrices. The monotone metric with function $f$ on $\cD_n$
is \cite{P96}
\begin{equation}
\begin{split}
\label{eq:hd-petz}
g_{f,\rho}^{(n)}(A,B)&=\Tr\big(A\,c_f(L_\rho,R_\rho)(B)\big),\\
c_f(x,y)&=\frac{1}{y\,f(x/y)}\,,
\end{split}
\end{equation}
where $L_\rho$ and $R_\rho$ denote the operators of left and right multiplication by $\rho$,
respectively. For $n=2$, with $\cD_2$ identified with the open Bloch ball $\cB$, this is the metric
\eqref{eq:metric}, so that $g_f^{(2)}=g_f$. We shall use the identities
\begin{equation}
\begin{split}
\label{eq:hd-kernel}
c_f(px,py)&=p^{-1}c_f(x,y),\\
c_f(L_\sigma,R_\sigma)(\sigma)&=I,
\end{split}
\end{equation}
for $p>0$ and $\sigma\in\cD_n$. The first one is immediate from the definition. The second one
follows by diagonalizing $\sigma$, since $c_f(x,x)=x^{-1}$.

\subsection{A totally geodesic warped product}

Let $n\ge3$, put $m=n-2$, and consider the embedding
\begin{equation}
\label{eq:hd-embedding}
\begin{split}
\iota:(0,1)\times\cD_2&\longrightarrow\cD_n,\\
(p,\sigma)&\longmapsto p\,\sigma\oplus\frac{1-p}{m}\,I_m\,.
\end{split}
\end{equation}
We denote its image by $\mathcal N_n$.

\begin{lemma}
\label{lem:hd-warp}
The submanifold $\mathcal N_n$ is totally geodesic for $g_f^{(n)}$, and its induced metric is
\begin{equation}
\label{eq:hd-induced}
\iota^*g_f^{(n)}=\frac{dp^2}{p(1-p)}+p\,g_f^{(2)}.
\end{equation}
Equivalently, in the coordinate $v=2\arcsin\sqrt p\in(0,\pi)$,
\begin{equation}
\label{eq:hd-warped}
\iota^*g_f^{(n)}=dv^2+\sin^2\Big(\frac v2\Big)\,g_f^{(2)}.
\end{equation}
\end{lemma}

\begin{proof}
Every unitary conjugation is an isometry of $g_f^{(n)}$. The submanifold $\mathcal N_n$ is the set of
fixed points of the action
\begin{equation*}
\rho\longmapsto(I_2\oplus U)\,\rho\,(I_2\oplus U)^*,
\end{equation*}
of the unitary group $U(m)$. Indeed, invariance under $U=-I_m$ forces the off-diagonal blocks of
$\rho$ to vanish, and invariance under all $U\in U(m)$ forces its lower diagonal block to be a
multiple of $I_m$. Positivity and the trace condition then give \eqref{eq:hd-embedding}. The action
is linear, so the tangent vectors to $\mathcal N_n$ are exactly the invariant tangent vectors. A
geodesic of $g_f^{(n)}$ issuing from a point of $\mathcal N_n$ with an invariant initial velocity is
mapped to itself by the action, by the uniqueness of geodesics, and hence stays in $\mathcal N_n$.
Thus $\mathcal N_n$ is totally geodesic. This argument applies also for $m=1$.

Let $(a,A)$ and $(b,B)$ be tangent vectors to $(0,1)\times\cD_2$ at $(p,\sigma)$, with
$\Tr A=\Tr B=0$. Their images under the differential of $\iota$ are
\begin{equation*}
\begin{split}
X&=(a\sigma+pA)\oplus\Big(-\frac{a}{m}\,I_m\Big),\\
Y&=(b\sigma+pB)\oplus\Big(-\frac{b}{m}\,I_m\Big).
\end{split}
\end{equation*}
Since $\rho=\iota(p,\sigma)$, $X$ and $Y$ are block diagonal, the two diagonal blocks contribute
independently to \eqref{eq:hd-petz}. Let $C_\sigma=c_f(L_\sigma,R_\sigma)$, which is self-adjoint
with respect to the Hilbert-Schmidt inner product. By \eqref{eq:hd-kernel}, the contribution of the
first block is
\begin{equation*}
\begin{split}
\frac1p\,\Tr\big((a\sigma+pA)\,C_\sigma(b\sigma+pB)\big)
&=\frac{ab}{p}+a\,\Tr B+b\,\Tr A+p\,g_{f,\sigma}^{(2)}(A,B)\\
&=\frac{ab}{p}+p\,g_{f,\sigma}^{(2)}(A,B),
\end{split}
\end{equation*}
where we have used $C_\sigma(\sigma)=I_2$ and $\Tr\sigma=1$. The contribution of the second block is
\begin{equation*}
\Tr\Big(\Big(-\frac am\,I_m\Big)\,\frac{m}{1-p}\,\Big(-\frac bm\,I_m\Big)\Big)=\frac{ab}{1-p}\,.
\end{equation*}
Adding the two terms yields
\begin{equation*}
g_{f,\rho}^{(n)}(X,Y)=\frac{ab}{p(1-p)}+p\,g_{f,\sigma}^{(2)}(A,B),
\end{equation*}
which is \eqref{eq:hd-induced}. Finally, $p=\sin^2\big(\frac v2\big)$ gives
$dp=\sin\big(\frac v2\big)\cos\big(\frac v2\big)\,dv$ and \eqref{eq:hd-warped}.
\end{proof}

\subsection{Proof of Theorem~\ref{thm:hd-main}}

By Lemma~\ref{lem:hd-warp}, the induced metric on $\mathcal N_n$ is the warped product
\begin{equation*}
dv^2+\chi(v)^2\,g_f^{(2)},\qquad\chi(v)=\sin\Big(\frac v2\Big).
\end{equation*}
For such a metric the sectional curvature of a plane containing $\d_v$ is $-\chi''/\chi$, and that
of a plane $\Pi$ tangent to the fiber at $\sigma$ is
$\big(K_{g_f^{(2)}}(\sigma,\Pi)-\chi'^2\big)/\chi^2$, where $K_{g_f^{(2)}}(\sigma,\Pi)$ denotes the
sectional curvature of the qubit metric \cite{P16}. The first of these is
\begin{equation}
\label{eq:hd-mixed}
-\frac{\chi''(v)}{\chi(v)}=\frac14\,.
\end{equation}
Since $\chi^2=p$ and $\chi'^2=\frac14(1-p)$, the second one is
\begin{equation}
\label{eq:hd-fiber}
K_{\mathcal N_n}(\sigma,\Pi)=\frac14+\frac{K_{g_f^{(2)}}(\sigma,\Pi)-\frac14}{p}\,.
\end{equation}
Since $\mathcal N_n$ is totally geodesic, these are also sectional curvatures of $g_f^{(n)}$.

\smallskip\noindent\emph{(i) implies (iii).} Suppose that the sectional curvature of $g_f^{(n)}$ is
bounded. Then the left hand side of \eqref{eq:hd-fiber} is bounded on $(0,1)\times\cD_2$. Letting
$p\to0$ with $\sigma$ and $\Pi$ fixed, we find that
\begin{equation*}
K_{g_f^{(2)}}(\sigma,\Pi)=\frac14\,,
\end{equation*}
for every $\sigma\in\cD_2$ and every plane $\Pi$. Thus the qubit metric $g_f^{(2)}$ has constant
sectional curvature $\frac14$, and $f=f_{1/2}=f_{WY}$ by Theorem~\ref{thm:main}. In fact only the
elementary part of that theorem is needed here, namely that the profile \eqref{eq:PhiK} with
$c=\frac12$ is the only candidate.

\smallskip\noindent\emph{(iii) implies (ii).} The Wigner-Yanase metric on $\cD_n$ is the pull-back
of the Hilbert-Schmidt metric under
the map $\rho\mapsto2\sqrt\rho$. Indeed, in an eigenbasis of $\rho$ the differential of this map
sends $A$ to the matrix with entries $2A_{ij}/(\sqrt{\lambda_i}+\sqrt{\lambda_j})$, which yields the
kernel $c_f(x,y)=4/(\sqrt x+\sqrt y)^2$ of $f_{WY}$ in \eqref{eq:hd-petz}. Since
$\Tr(2\sqrt\rho)^2=4$, the image is an open subset of the sphere of radius $2$ in the real Hilbert
space of self-adjoint matrices, and so the sectional curvature is $\frac14$ \cite{GI03}.

\smallskip\noindent\emph{(ii) implies (i).} This is obvious. The proof of
Theorem~\ref{thm:hd-main} is complete.

\subsection{Remarks}

\begin{remark}
By \eqref{eq:hd-mixed}, for every monotone metric on $\cD_n$, $n\ge3$, the sectional curvature of the
planes tangent to $\mathcal N_n$ and containing the weight direction $\d_v$ is equal to $\frac14$.
In particular, the value $\frac14$ of Theorem~\ref{thm:hd-main} is determined by the classical
Fisher metric of the weight $p$, and not by the function $f$.
\end{remark}

\begin{remark}
\label{rem:hd-family}
For the metrics generated by the functions $f_c$ of Theorem~\ref{thm:main}, formula
\eqref{eq:hd-fiber} reads
\begin{equation*}
K_{\mathcal N_n}(\sigma,\Pi)=\frac14+\frac{c^2-\frac14}{p}\,.
\end{equation*}
Their behavior for $n\ge3$, as $p\to0$, is thus as follows:
\begin{equation*}
\begin{array}{c|c}
c & \text{sectional curvature on the planes tangent to the fiber}\\ \hline
0\le c<\frac12 & \text{tends to }-\infty\\[1mm]
c=\frac12 & \text{is equal to }\frac14\\[1mm]
\frac12<c\le1 & \text{tends to }+\infty
\end{array}
\end{equation*}
In particular, the monotone metric generated by $f_0$, which is flat on the qubit, has arbitrarily
negative sectional curvatures on $\cD_n$ for $n\ge3$, while the Bures-Helstrom metric has
arbitrarily large positive ones. For the Bures-Helstrom metric, a divergence of the scalar curvature
near states of lower rank was found, for $n\ge3$, in \cite{HHGC26}. The limit $p\to0$ corresponds to states approaching the boundary of
$\cD_n$, where the qubit block carries a vanishing weight.
\end{remark}

\begin{remark}
Theorem~\ref{thm:hd-main} concerns the sectional curvature. The equivalence of constant scalar
curvature, the Einstein condition, and constant sectional curvature established on the qubit in
Theorem~\ref{thm:main} does not extend to $n\ge3$ by the argument above, since a totally geodesic
submanifold of an Einstein manifold, or of a manifold of constant scalar curvature, need not inherit
either property. For the Wigner-Yanase metric all three conditions hold, with
\begin{equation*}
\begin{split}
\Ric&=\frac{n^2-2}{4}\,g_{WY},\\
\Scal&=\frac{(n^2-1)(n^2-2)}{4}\,,
\end{split}
\end{equation*}
see \cite{GI03}. The classification of the Einstein monotone metrics, and of the monotone metrics of
constant scalar curvature, for $n\ge3$ is not addressed here.
\end{remark}

\section*{Use of AI tools}

The author made extensive use of two large language models, Claude Fable 5.2 (Anthropic) and ChatGPT Astra 6.3 (OpenAI), in the course of this research and in the preparation of the manuscript. Both models contributed substantively to the mathematical development of the paper.

The family $f_c$, the initial formulation of the qubit classification theorem, and the harmonic-function argument of Section~\ref{sec:proof} emerged from an extended exchange with Claude. Claude also produced the first draft of the manuscript and assisted with symbolic and high-precision numerical calculations, the
literature search, and subsequent revisions.

ChatGPT reviewed successive drafts of the manuscript and suggested several extensions of the original results. These included the equivalence of constant scalar and constant sectional curvature on the qubit, the completion of the integral representation of $f_c$, and the higher-dimensional classification of
Theorem~\ref{thm:hd-main}, including the bounded-curvature criterion and the warped-product argument of
Section~\ref{sec:higher-dim}. ChatGPT also produced a preliminary draft of the higher-dimensional argument.

The author formulated the original problem, directed the research, evaluated the proposed arguments, and checked the mathematical statements, proofs, and references. The author takes full responsibility for the content of the paper, including any errors.

\end{document}